\documentclass[12pt]{article}
\usepackage{sbc-template}
\usepackage{graphicx,url}
\usepackage[utf8]{inputenc}
\usepackage[english]{babel}

\usepackage[T1]{fontenc}
\usepackage{amsmath}
\usepackage{booktabs}
\usepackage{caption}

\usepackage{comment} 
\usepackage[autostyle,portuguese=brazilian]{csquotes} 
\usepackage{float} 
\usepackage{lipsum} 
\usepackage{outlines} 
\usepackage{tabularx} 
\usepackage{listings} 
\usepackage{xcolor} 
\usepackage{dcolumn} 
\usepackage{units}
\usepackage{tikz} 
\usetikzlibrary{arrows.meta, positioning, fit, shapes.geometric, backgrounds}

\colorlet{numb}{blue!80!black}

\lstdefinelanguage{json}{
    numbers=left,
    stepnumber=1,
    numbersep=4pt,
    showstringspaces=false,
    breaklines=true,
    string=[s]{"}{"},
    comment=[l]{...},
    morekeywords={true,false,null},
    keywordstyle=\color{magenta!80!black}\bfseries,
    stringstyle=\color{green!65!black},
    commentstyle=\color{black!40}\itshape,
    literate=
        *{0}{{{\color{numb}0}}}{1}
         {1}{{{\color{numb}1}}}{1}
         {2}{{{\color{numb}2}}}{1}
         {3}{{{\color{numb}3}}}{1}
         {4}{{{\color{numb}4}}}{1}
         {5}{{{\color{numb}5}}}{1}
         {6}{{{\color{numb}6}}}{1}
         {7}{{{\color{numb}7}}}{1}
         {8}{{{\color{numb}8}}}{1}
         {9}{{{\color{numb}9}}}{1}
}

\title{SITA Anonymizer: A tool for data anonymization\\
}

\author{Luana T. Thomas\inst{1}, Avelino F. Zorzo\inst{1}}

\address{Pontifical Catholic University of Rio Grande do Sul - PUCRS
  \email{luana.thomas@hotmail.com, avelino.zorzo@pucrs.br}
}

\begin{document}
\maketitle

\begin{abstract}

The growing availability of public datasets has amplified concerns about the online exposure of personal data. In response to that, privacy regulations such as GDPR in Europe and LGPD in Brazil have established strict guidelines for the handling of personal information. In practice, enforcing these regulations often requires multiple anonymization techniques to balance data protection with utility. To address that, this paper presents the SITA Anonymizer, an application that implements the SITA privacy model. The tool allows users to define and preview anonymization rules by data type and privacy level, with automatic k-anonymity computation to evaluate the effectiveness of each configuration. The system supports predefined and user-defined data types. 

\end{abstract}

\section{Introduction}
\label{sec:introduction}

The extensive use of connected technologies, from smartphones and wearables to virtual assistants, has made data sharing a constant part of everyday life. As systems become more advanced at understanding user behavior, the demand to collect and analyze personal information has grown. However, this increase in data collection has raised growing concerns about privacy in the digital environment. 

While data breaches remain a major concern, user data is also vulnerable to a range of privacy attacks. Some of the most well-known involve reidentification, tracing attacks, and data reconstruction \cite{artigo15}. These attacks not only compromise information security but also put individual privacy at risk and can result in real harm \cite{Neu2018} \cite{Neu2019}. In response to these challenges, privacy regulations such as the European General Data Protection Regulation\footnote{\url{gdpr-info.eu}} (GDPR) and Brazil’s Lei Geral de Proteção de Dados\footnote{\url{www.planalto.gov.br/ccivil_03/_ato2015-2018/2018/lei/l13709.htm}} (LGPD) have been introduced. These laws establish strict responsibilities regarding the collection, processing, and storage of personal data, requiring developers and researchers to implement appropriate privacy-preserving techniques to minimize data exposure.

To ensure data privacy, several anonymization strategies and privacy models have been proposed, including the k-anonymity metric\cite{artigo17} and the differential privacy model\cite{artigo16},
but while these approaches protect against information leakage, they often reduce the level of detail in the data, which can negatively impact its usefulness for machine learning tasks. In many cases, stronger privacy guarantees lead to lower model performance, creating a trade-off between privacy and predictive accuracy.

To address this issue, the SITA (Spatial, Identity, Temporal, and Activity) model \cite{artigo4} proposes a multidimensional approach to privacy. By classifying data and assigning independent privacy levels to each dimension, SITA enables users to apply targeted anonymization strategies, including generalization, suppression, and perturbation. This flexibility supports a more balanced trade-off between data utility and privacy.

\begin{figure}[H]
    \centering
    \includegraphics[width=0.95\linewidth]{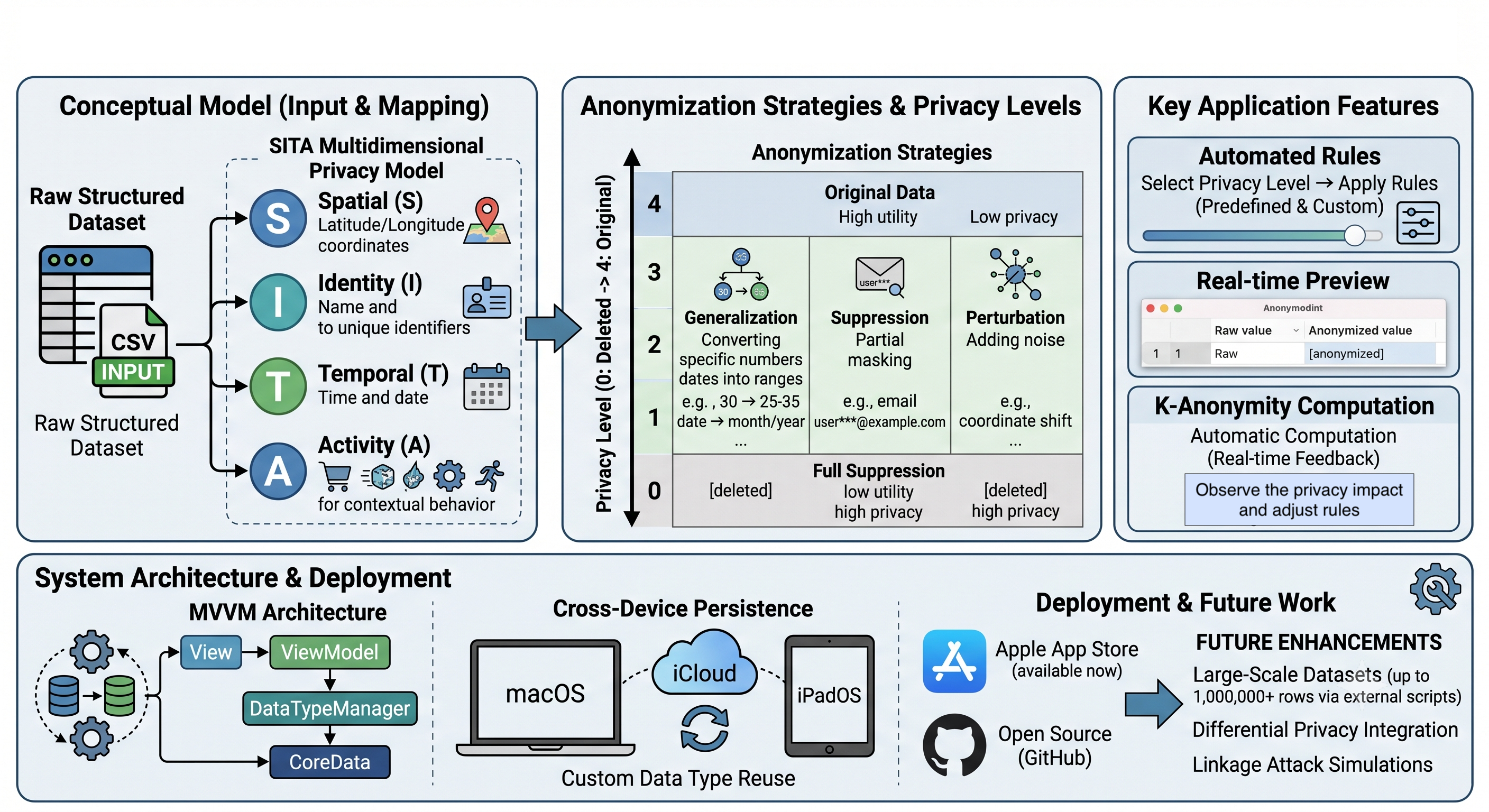} 
    \caption{SITA Anonymizer structure }
    \label{fig:SITA}
\end{figure}

This work presents the SITA Anonymizer, a software tool created to implement the SITA privacy model across diverse datasets. Developed as a cross-platform application for macOS and iPadOS using SwiftUI, the tool implements the model's theoretical principles as a functional, accessible solution (see Figure \ref{fig:SITA}. The SITA Anonymizer allows users to define anonymization rules for attributes and assign privacy levels to each dataset dimension through an interactive interface. By combining real-time previews, customizable rule sets, and automated privacy evaluation, the application enables effective data anonymization without requiring advanced technical expertise.

The remainder of this paper is organized as follows. Section \ref{sec:background} presents the theoretical context and related work, including privacy models and anonymization techniques. Section \ref{sec:development} describes the system design and implementation details of the SITA Anonymizer. Section \ref{sec:results} presents the evaluation results, including unit testing, dataset-based analysis, and usability considerations.  Finally, Section \ref{sec:conclusion} summarizes the main contributions and reflects on the practical applicability of the proposed solution. 


\section{Background and Related Work}
\label{sec:background}



The SITA model \cite{artigo4} is a conceptual model designed to mitigate the limitations of binary and one-dimensional approaches to privacy. It organizes personal data into four independent dimensions: Spatial, Identity, Temporal, and Activity, each representing a distinct aspect of user-related information: \textbf{Spatial (S):} Information about the user’s geographic position (e.g., coordinates); \textbf{Identity (I):} Attributes that directly or indirectly identify the individual (e.g., name); \textbf{Temporal (T):} Time-related data, such as timestamps of activities or location reports; \textbf{Activity (A):} Contextual information about user behavior, actions, or preferences.


Data privacy has become an increasingly critical concern in modern digital systems, especially as data collection and sharing expand. To mitigate risks related to unauthorized access and reidentification, several anonymization techniques have been proposed, including k-anonymity \cite{artigo17} and differential privacy \cite{artigo16}. In this work, k-anonymity is integrated with the SITA model. Unlike binary privacy models that apply the same level of protection to all data, SITA allows different levels of privacy for each type of information. This flexibility allows adjusting the anonymization to the characteristics of the data, but it also demands attention to avoid losing too much information or compromising privacy.

The methodology proposed by Thomas et al. \cite{artigo14} - which compares the model's performance before and after anonymization using the SITA model - was used as a reference during the design of this work but is not applied in the current evaluation.



\section{Model Development}
\label{sec:development}

The SITA Anonymizer was designed as a data anonymization tool that translates the theoretical principles of the SITA model into a practical, accessible solution. Developed entirely using SwiftUI for macOS and iPadOS, the tool focuses on providing a flexible interface for users to define, preview, and apply anonymization rules across different datasets. The core objective was to provide a scalable, maintainable structure that supports assigning different levels of privacy to each data dimension while maintaining usability and performance. By combining interactive previews, real-time k-anonymity evaluation, and support for default and custom data types, the application enables anonymization adapted to different datasets and use cases.

The tool was built following Model–View–ViewModel (MVVM) architecture principles \cite{Anderson2012} and used Core Data for local persistence, integrated with CloudKit for synchronization across devices. It includes the automatic application of anonymization rules based on the selected privacy level for each data dimension, reducing the need for manual configuration, and integrates with native Swift testing tools to ensure reliability and correctness.


\subsection{Architecture}

As mentioned earlier, the SITA Anonymizer was developed following the MVVM architectural pattern, which promotes a clear separation of concerns and enhances modularity and testability. This structure was beneficial for SwiftUI development, where view state management and reactive updates are essential.

At the core of the system is the DataTypeManager, a shared component that manages all data types (default and custom), fetches rule configurations, and applies anonymization logic. This manager is accessible throughout the app and serves as the main interface for querying and transforming data. Each view in the application is associated with a dedicated ViewModel that encapsulates its business logic and state. For persistence, the application uses Core Data, which stores system-defined and user-defined data types, along with their corresponding rules for each SITA level. The data is structured in two main entities: \textit{DataTypeEntity} and \textit{SitaLevelRuleEntity}, which are mapped to Swift structs for use within the app.


Navigation and application state are managed by a centralized Coordinator object that maintains information about the loaded dataset, the current anonymization progress per dimension, and the sidebar selection. Figure \ref{fig:SITA} provides a high-level overview of the application's architecture, illustrating how its main components interact.

\begin{table*}[htbp]
\centering
\caption{List of anonymization rules supported by the SITA Anonymizer}
\scriptsize
\label{tab:anonymizationRules}
\begin{tabular}{|l|p{5cm}|p{5cm}|}
\hline
\textbf{Rule} & \textbf{Description} & \textbf{Parameters} \\
\hline
\texttt{none} & Keeps the original value without modification. & — \\
\texttt{removeAll} & Deletes the value completely, replacing it with \texttt{[deleted]}. & — \\
\texttt{leftAbbreviation} & Abbreviates the first \textit{N} words of the text. & \texttt{numberOfWords: Int} \\
\texttt{rightAbbreviation} & Abbreviates the last \textit{N} words of the text. & \texttt{numberOfWords: Int} \\
\texttt{centerAbbreviation} & Abbreviates all words except the first and last. & — \\
\texttt{maskCharacter} & Replaces a range of characters with asterisks starting at a given index. &
\begin{tabular}[t]{@{}l@{}}
\texttt{numberOfOmissions: Int} \\
\texttt{startAt: Int}
\end{tabular} \\
\texttt{maskText} & Removes a number of words starting from a given index. &
\begin{tabular}[t]{@{}l@{}}
\texttt{numberOfWords: Int} \\
\texttt{startAt: Int}
\end{tabular} \\
\texttt{generalizeNumber} & Groups numeric values into ranges of specified size. & \texttt{interval: Double} \\
\texttt{roundNumber} & Rounds numeric values to the nearest specified value. & \texttt{toNearest: Double} \\
\texttt{generalizeDate} & Reduces date precision according to selected granularity. &
\begin{tabular}[t]{@{}l@{}}
Granularity: \\
\texttt{fullDate,}\\
\texttt{monthYear,}\\
\texttt{year,}\\
\texttt{roundedYear5}
\end{tabular} \\
\texttt{generalizeTime} & Reduces time precision based on the selected granularity. &
\begin{tabular}[t]{@{}l@{}}
Granularity: \\
\texttt{fullTime,}\\ 
\texttt{halfHour,}\\ 
\texttt{hour,}\\ 
\texttt{4hourRange}
\end{tabular} \\
\texttt{generalizeDateTime} & Applies separate generalization rules to date and time. &
\begin{tabular}[t]{@{}l@{}}
\texttt{dateRule} \\
\texttt{timeRule }
\end{tabular} \\
\texttt{email} & Masks parts of the email address depending on the strategy. &
\begin{tabular}[t]{@{}l@{}}
\texttt{Level:} \\
\texttt{maskAll, }\\
\texttt{maskDomainOnly, }\\
\texttt{partialUserName}
\end{tabular} \\
\texttt{coordinates} & Reduces the precision of latitude and longitude by rounding to predefined levels. &
\begin{tabular}[t]{@{}l@{}}
Rounded to: \\
\texttt{nearest multiple of 5} \\
\texttt{nearest integer} \\
\texttt{two decimal places} \\
\end{tabular} \\
\texttt{address} & Removes address components based on the selected level. &
\begin{tabular}[t]{@{}l@{}}
Granularity \\
\texttt{countryOnly,} \\
\texttt{cityStateCountry,} \\
\texttt{neighborCityStateCountry}
\end{tabular} \\
\hline
\end{tabular}
\end{table*}

\subsection{Localization and Language Support}

To improve accessibility and usability for a broader audience, the SITA Anonymizer offers full support for Brazilian Portuguese and English.  The app automatically adapts to the language preferences set in the user's device settings, providing a smooth, consistent experience for speakers of either language. English is set as the default language, but if the system language is set to Portuguese, the interface will switch accordingly.

\subsection{Data Types and Anonymization Rules}

A key concept in the SITA Anonymizer is the distinction between anonymization rules and data types. Anonymization rules define individual transformations, such as masking, rounding, or generalization. Data types are composed by assigning a rule to each of the five SITA privacy levels, ranging from level 0 (maximum suppression) to level 4 (no modification).

The application supports default data types, which come pre-configured in the system, and custom data types, which can be defined by the user through the interface. This distinction between anonymization rules and data types allows the system to remain modular and extensible. A single rule can be reused across multiple data types, and users can compose their own types by assigning specific rules to each privacy level. This design enables the tool to accommodate a wide range of data structures while giving users full control over how their information is transformed.

Default types include commonly sensitive attributes such as Name, Phone Number, Address, Date, Time, Email, Coordinates, Salary, and others. For each of these, predefined rules are loaded automatically on first launch and stored persistently in Core Data. These rules were tested and validated using unit tests to ensure correct behavior at each privacy level. Table \ref{tab:anonymizationRules} lists all anonymization rules available in the system, along with a brief description and the parameters (if any) that can be configured. These rules serve as the building blocks for data types and support a wide range of anonymization techniques, including suppression, abbreviation, masking, rounding, and generalization across textual, numerical, temporal, and spatial data.

Users can create custom types directly within the application via a dedicated interface. When creating a custom type, the user provides: a name identifying the custom data type; an example value illustrating the expected input format; and a rule assigned to each of the SITA levels 1 through 3, selected from the available anonymization strategies. Rules for level 0 (full suppression) and level 4 (no modification) are standardized across all types. Rules for intermediate levels are fully configurable and include transformations such as text abbreviation, pattern masking, numeric rounding, generalization of dates or coordinates, among others.


\subsection{K-Anonymity Computation}

To help users evaluate the impact of applied anonymization strategies, the SITA Anonymizer automatically calculates the k-anonymity of the entire dataset and of each individual dimension after transformations are applied. This metric provides a quantitative indicator of privacy by measuring the minimum number of records that share the same combination of key attributes, thereby making individual reidentification more difficult. The calculation is executed in real time whenever a user applies a rule or changes the selected SITA level. This allows the user to immediately observe the privacy impact of their choices and adjust rules accordingly to achieve stronger anonymization when necessary. This real-time feedback is designed to help users choose configurations that balance protection and practical usability.

\subsection{iCloud Persistence}

To provide a consistent user experience across devices, the SITA Anonymizer uses iCloud to automatically synchronize custom data types. All configurations are securely stored in a private container associated with the user’s Apple ID, ensuring synchronization between macOS and iPadOS without requiring manual steps. The persistence layer was implemented using Core Data, Apple’s native framework for managing structured local data. Core Data supports object-oriented data modeling, enabling the definition of entities, attributes, and relationships, as well as operations for querying, inserting, and deleting data. To ensure synchronization across multiple devices logged into the same iCloud account, the project integrates CloudKit, Apple’s cloud-based service for secure data replication. Synchronization occurs in the background, keeping data up to date across all devices signed into the same iCloud account.




\subsection{User Flow and Interface Overview}

\begin{figure}[H]
    \centering
    \includegraphics[width=0.49\linewidth]{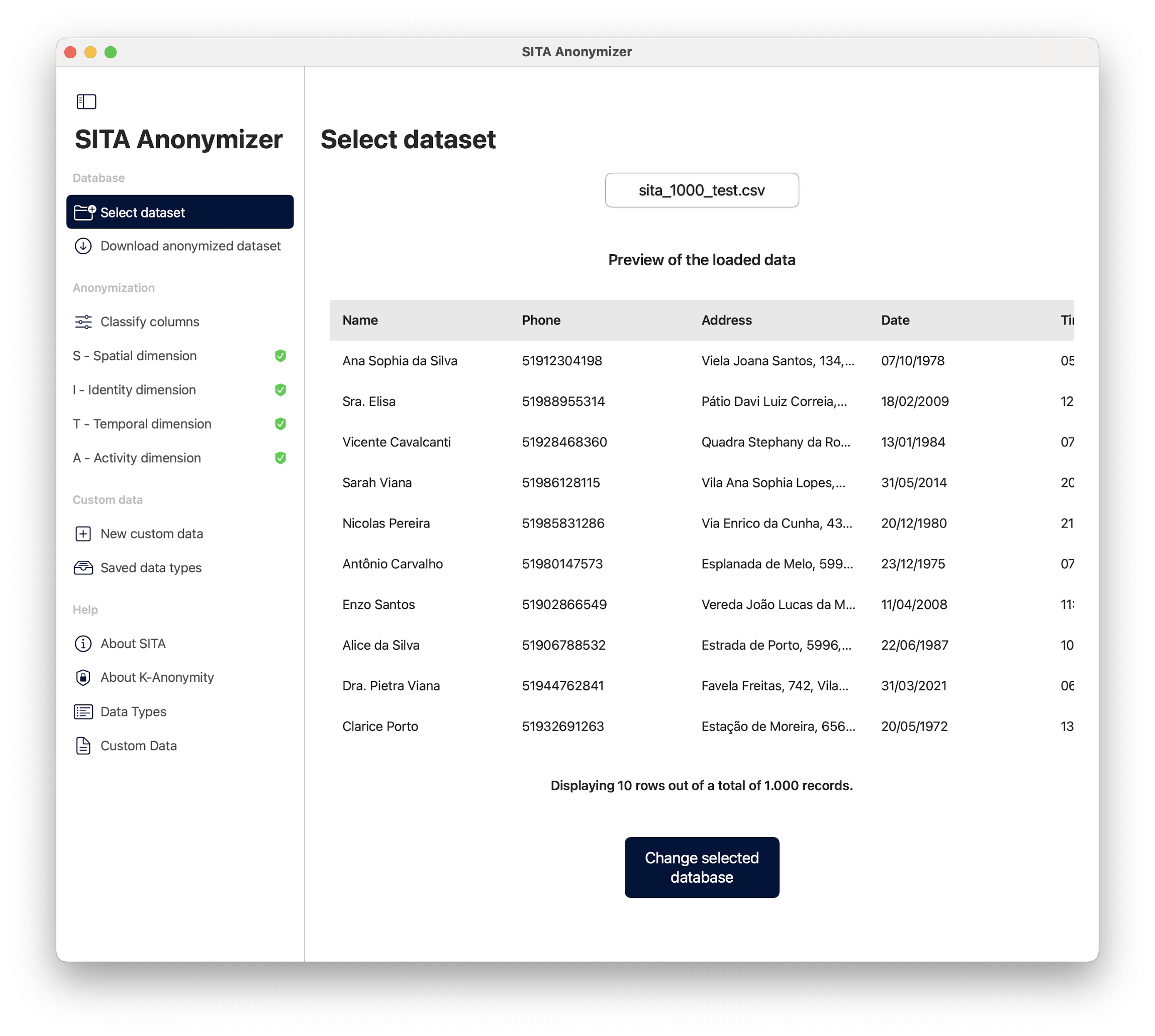} 
    \includegraphics[width=0.49\linewidth]{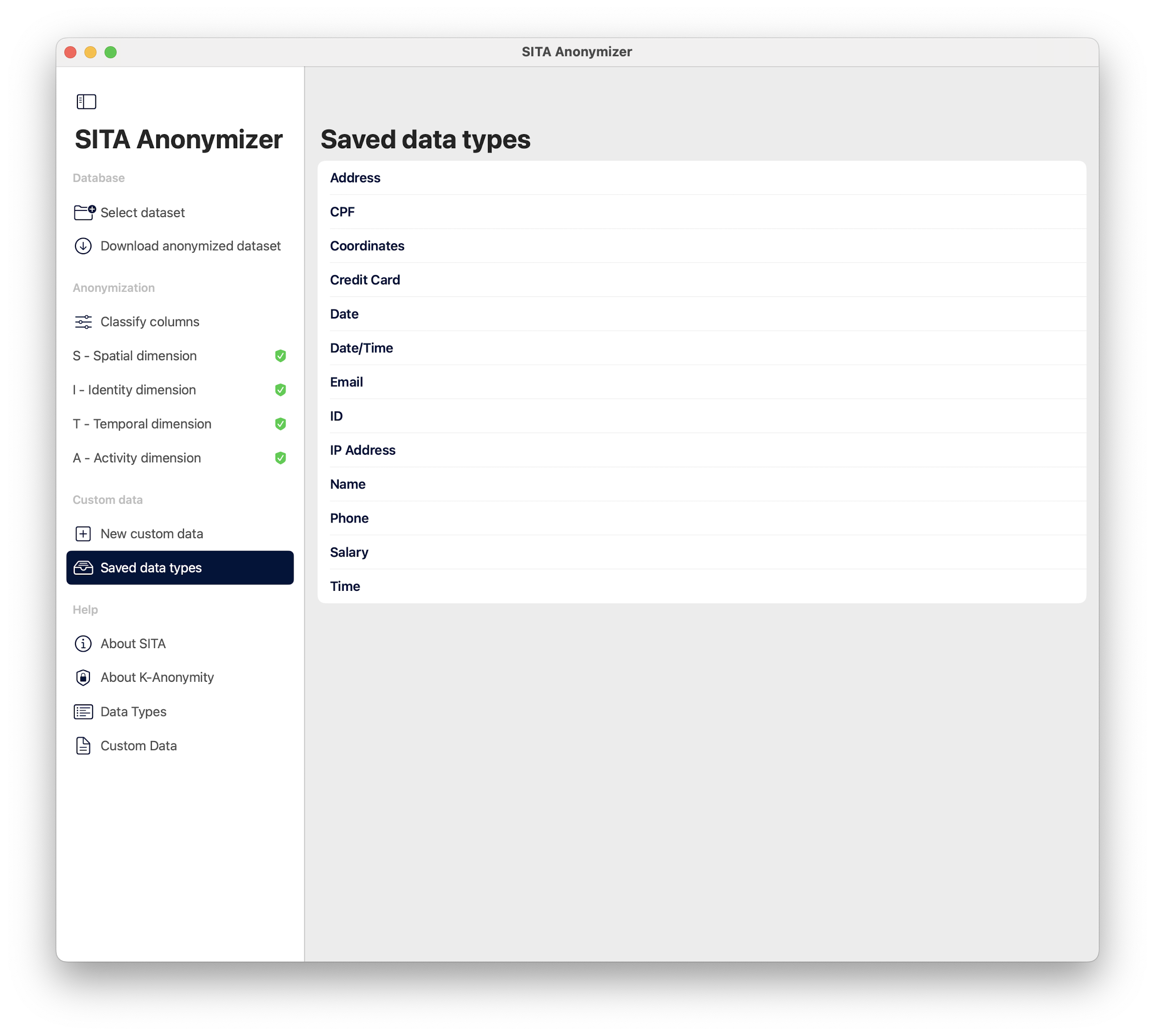} 
    \caption{a. Importing a CSV file; b. List of available data types}
    \label{fig:flow1}
\end{figure}

\begin{figure}[H]
    \centering
    \includegraphics[width=0.49\linewidth]{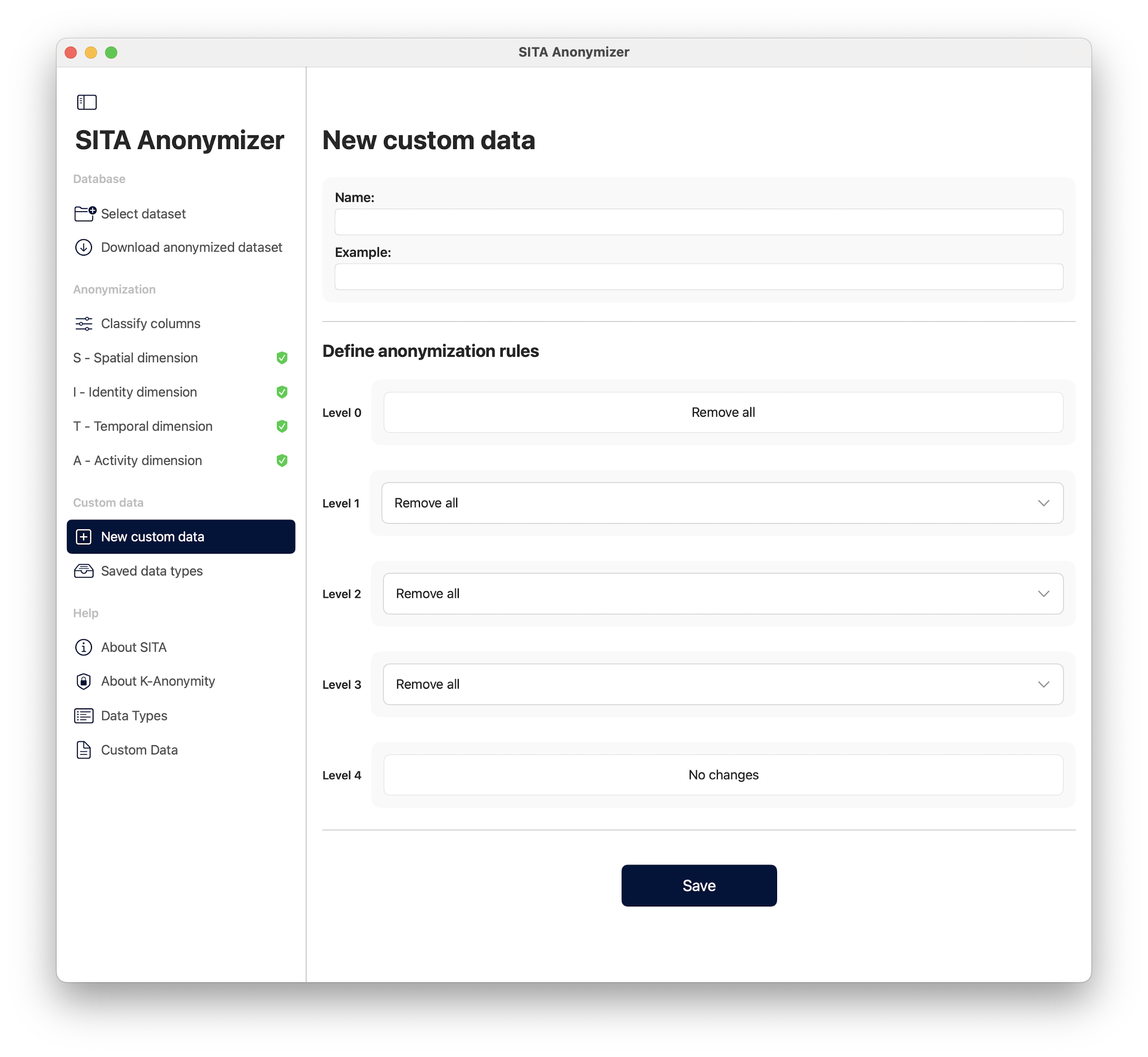} 
    \includegraphics[width=0.49\linewidth]{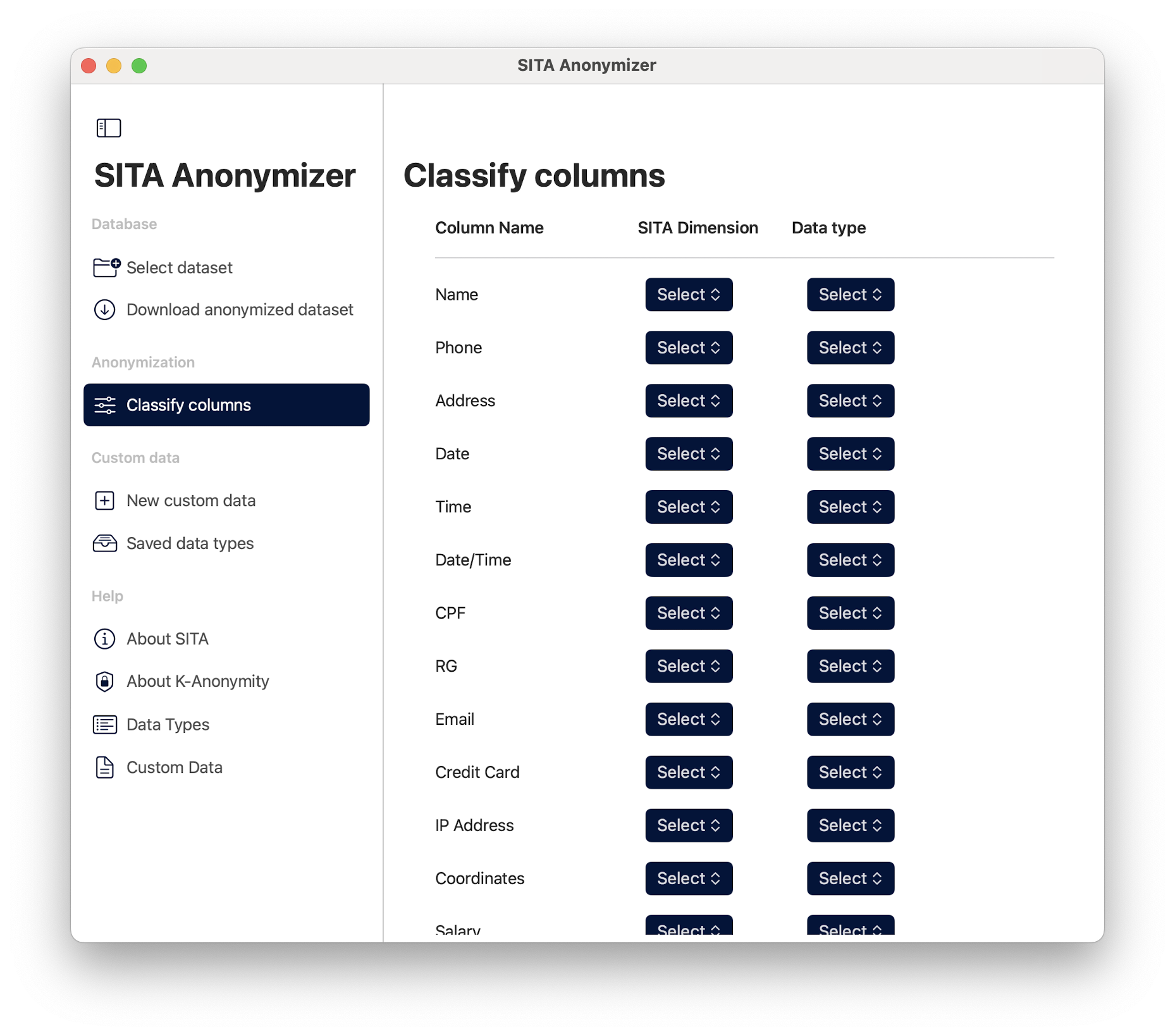} 
    \caption{a. Creating a custom data type with associated anonymization rules; \\b. Classifying dataset columns by SITA dimensions and data types}
    \label{fig:flow3}
\end{figure}

This subsection provides an overview of the user interaction flow in the SITA Anonymizer, with interface screenshots illustrating each step. The process includes dataset import, definition of custom data types, column mapping to SITA dimensions, application of level-specific anonymization rules, and export of the transformed dataset.  Figure \ref{fig:flow1}.a shows the initial step of the workflow, in which the user imports a CSV dataset via the application’s interface. After importing the dataset, the user must classify each column by identifying its data type and corresponding SITA dimension. This classification ensures that the appropriate anonymization rules are applied to each attribute. The user can choose from predefined data types already saved in the application, as shown in Figure \ref{fig:flow1}.b, or create custom types when necessary, as illustrated in Figure \ref{fig:flow3}.a. 

Once the data types have been defined, the user can proceed to map each dataset column by assigning both a SITA dimension and a corresponding data type, as shown in Figure~\ref{fig:flow3}.b.

\begin{figure}[H]
    \centering
    \includegraphics[width=0.49\linewidth]{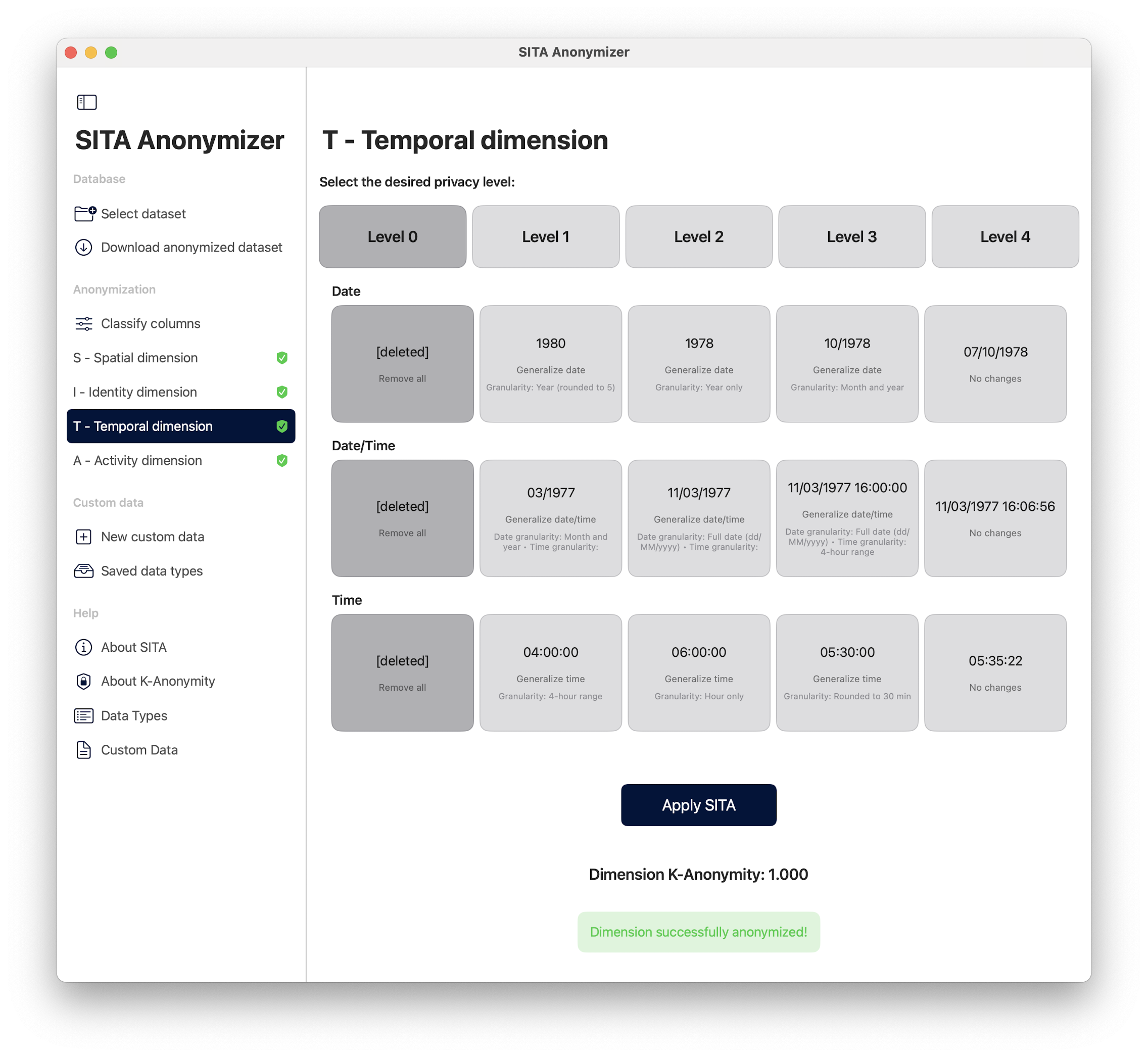} 
    \includegraphics[width=0.49\linewidth]{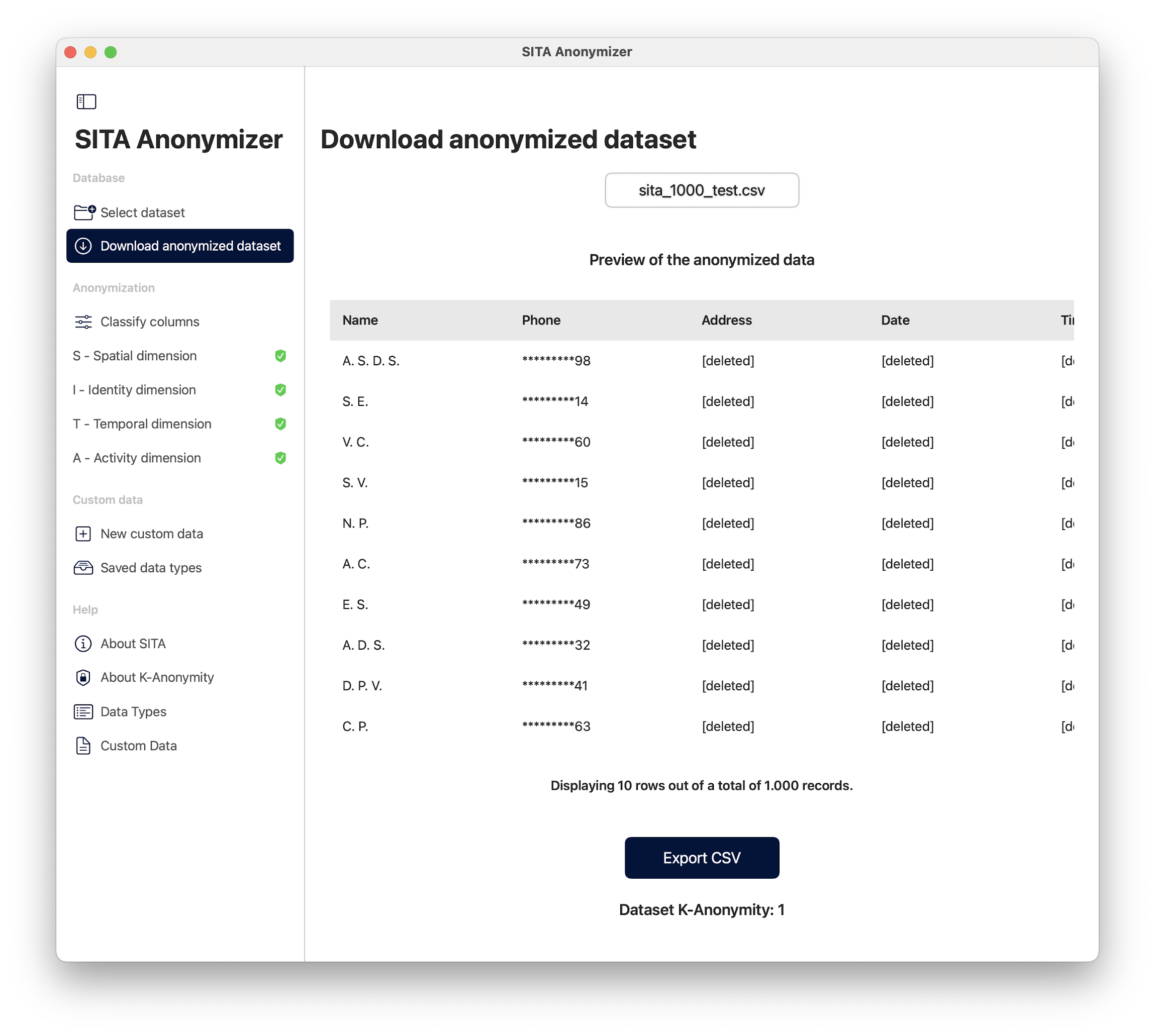} 
    \caption{a. Applying SITA anonymization rules: level 0 in the temporal dimension; b. Exporting the anonymized dataset}
    \label{fig:flow5}
\end{figure}

After completing the column mapping process, the user can apply the anonymization rules. The interface displays a preview of the first value in each column, allowing the user to visualize the effect of the selected rule in real time. Additionally, descriptions clarify the transformations associated with each data type. The user then selects an anonymization level from 0 to 4 and applies the corresponding transformation. The application also computes the k-anonymity value of the resulting dataset. In the example shown in Figure~\ref{fig:flow5}.a, the dataset contains exactly 1,000 records, and the computed value is k = 1000, indicating that every record is indistinguishable from at least 999 others based on the selected attributes and applied rules.

Figure~\ref{fig:flow5}.b shows the export screen. Once all anonymization steps are complete, the user can export the resulting dataset in CSV format. The anonymized data can then be safely used for a variety of purposes, including data sharing, statistical analysis, and machine learning, without exposing sensitive personal information.

To complement the anonymization workflow, the application also provides integrated help screens that guide users through the key concepts. These include clear explanations of the SITA privacy model, the definition and relevance of k-anonymity, and the purpose of data types in the anonymization process. The help options also detail how to create and configure custom data types, enabling users to adapt the tool to diverse datasets and privacy requirements.

\subsection{Tools and Resources}

This project was developed using planning, development, and deployment tools to support an efficient workflow, code maintainability, and practical testing throughout the development process: 
\textbf{Figma:} Figma was used during the design phase to prototype and visualize the application's user interface. It provided an environment for experimenting with layout ideas, validating interaction flows, and aligning the visual structure before implementation in SwiftUI;  \textbf{SwiftUI:} SwiftUI is Apple’s declarative framework for building user interfaces across all Apple platforms using a single set of tools and APIs. It allows developers to create views by describing their structure and behavior in code. In this project, SwiftUI was used to build the entire interface for macOS and iPadOS, enabling faster development through live previews, built-in accessibility, and a simplified syntax for managing layout, styling, and data flow; \textbf{Trello:} Trello was used to manage tasks and organize development sprints according to the Scrum methodology. Its visual board system helped track progress, define priorities, and maintain a clear overview of the project workflow throughout the development cycle; \textbf{Apple Developer Account:} An active Apple Developer account was used to deploy the app on real devices during development and to distribute it via the App Store, making the tool publicly accessible.



\section{Validation and Results}
\label{sec:results}

To ensure that the SITA Anonymizer application works correctly, several tests were conducted throughout the development process. Initially, unit tests were implemented using the XCTest framework to verify the behavior of anonymization rules. Subsequently, practical tests were conducted on real-world datasets to evaluate overall functionality, performance, and responsiveness under realistic usage conditions.


For each data type — such as Name, Phone Number, Address, CPF (Brazilian personal ID number), Email, and others — expected transformations were defined and verified for privacy levels 0 through 4. These tests ensure that the anonymization rules apply the appropriate masking or generalization strategies and consistently produce the expected outputs. Table \ref{tab:anonymizationExamples} presents example outputs for selected data types at different privacy levels, illustrating how each rule transforms the original input.

\begin{table*}[t]
\centering
\caption{Examples of anonymization levels for data types
\\ 
\scriptsize 
\textit{Note: All data shown in this table are fictitious and used for illustrative purposes only.}}
\label{tab:anonymizationExamples}
\begin{tabular}{|c|c|c|}
\hline
\textbf{Data Type} & \textbf{Privacy Level} & \textbf{Example Output} \\ \hline
Name 
& Level 0 & {[}deleted{]} \\
& Level 1 & A. S. D. S. \\
& Level 2 & Ana Sophia D. S. \\
& Level 3 & Ana S. D. Silva \\
&Level 4 & Ana Sophia da Silva \\ \hline


Address
& Level 0 & {[}deleted{]} \\
& Level 1 & Brasil \\
& Level 2 & Borba, AM, Brazil \\
& Level 3 & Bom Fim, Borba, AM, Brazil \\
&Level 4 & Viela Joana Santos, 134, Bom Fim, Borba, AM, Brazil \\ \hline

CPF
& Level 0 & {[}deleted{]} \\
& Level 1 & ***.***.***-56 \\
& Level 2 & 057.***.***-56 \\
& Level 3 & 057.682.***-56 \\
& Level 4 & 057.682.394-56 \\ \hline

Email
& Level 0 & {[}deleted{]} \\
& Level 1 & ***@***.com \\
& Level 2 & ***@gmail.com \\
& Level 3 & an***04@gmail.com \\
& Level 4 & ana-sophia04@gmail.com \\ \hline
\end{tabular}
\end{table*}

In addition to verifying individual transformations, tests were included to ensure that all default data types are correctly registered and available for selection. This validation ensures the tool behaves as expected when used with the default configuration.

\subsection{Functional Validation with Real Datasets}

The functionality of the SITA Anonymizer was further validated through multiple scenarios simulating practical use cases. Tests were performed on both small and large datasets to evaluate correctness, coverage, and compatibility across different data types. One of the main test datasets was based on the work by Thomas et al. \cite{artigo14} and contained approximately 190,000 records. The application successfully handled the anonymization process without performance degradation, demonstrating stability for mid-sized datasets. In addition, a synthetic dataset was created with one column per predefined data type and 1,000,000 rows, enabling systematic validation of all default anonymization strategies at scale. At this volume, the system began to show signs of reduced performance, particularly during data transformation and preview rendering. However, it continued to support core operations, including rule application and data export. Handling significantly larger datasets is not guaranteed and may require future optimizations.

Test cases confirmed correct parsing and anonymization of fields such as names, phone numbers, addresses, dates, timestamps, identification numbers (CPF/RG), emails, credit card numbers, IP addresses, coordinates, and salary values.

\subsection{Performance Assessment and Limitations}

During performance evaluation, the system demonstrated the ability to handle datasets with up to 1,000,000 records on a MacBook M1 Pro with 16GB RAM, without critical memory or rendering issues. The processing was entirely in-memory, with SwiftUI rendering previews and handling user interactions in real time.

Although the system performed reliably under these conditions, certain limitations were observed: only CSV input is currently supported; processing speed may decrease with large datasets, depending on the number of rows and columns; the anonymization process is not yet parallelized or optimized for high-volume workflows, but remains usable with datasets of up to 1,000,000 rows.

The tests confirmed the correctness and practical viability of the SITA Anonymizer in real-world usage scenarios. However, they also highlighted key areas for improvement in scalability, interoperability, and performance optimization.

\section{Conclusion}
\label{sec:conclusion}

This paper presented the development of the SITA Anonymizer, a privacy-focused tool that anonymizes structured datasets using the SITA model. By allowing flexible rule configuration per data type and privacy level, the tool supports granular anonymization while maintaining usability and transparency. The application was built using SwiftUI and follows an MVVM architecture, enabling real-time previews of anonymized data, automated k-anonymity computation, and persistence of default and user-defined configurations. To the best of our knowledge, the SITA Anonymizer is the first publicly available application that implements the SITA model as a concrete software solution for data anonymization.

The SITA Anonymizer contributes to the growing landscape of privacy-preserving technologies by offering a user-friendly and extensible platform that empowers individuals to better control data exposure. Future developments will focus on scalability and integration with additional privacy models to further enhance its practical impact \cite{artigo1}.


The SITA Anonymizer is publicly available in the Apple App Store\footnote{\url{https://apps.apple.com/br/app/sita-anonymizer/id6746106770}}, and it is also available as open source on GitHub\footnote{\url{https://github.com/luanatthomas/sitaApp}}.



\bibliographystyle{IEEEtran}
\bibliography{references}

\end{document}